\documentclass[twocolumn]{aastex631}
\usepackage{epstopdf} 
\usepackage{comment} 
\usepackage{multirow}
\usepackage{booktabs}
\usepackage{threeparttablex}

\usepackage{longtable}

\begin{document}

\title{Long-term Multiwavelength Variability of the Luminous Radio-quiet Quasar PG~1416$-$129}

\author{Cheng Gao}
\affiliation{Guangxi Key Laboratory for Relativistic Astrophysics, School of Physical Science and Technology, Guangxi University,  Nanning 530004, People's Republic of China}
\affiliation{National Astronomical Observatories, Chinese Academy of Sciences,  Beijing
100101,  People's Republic of China}
\affiliation{School of Astronomy and Space Science,  University of Chinese Academy of Sciences, Beijing,  People's Republic of China}
\email{gaocheng@nao.cas.cn}

\author{Alexei V. Filippenko}
\affiliation{Department of Astronomy,  University of California,  Berkeley,  CA 94720-3411,  USA}

\author{Su Yao}
\affiliation{National Astronomical Observatories, Chinese Academy of Sciences,  Beijing 100101,  People's Republic of China}

\author{WeiKang Zheng}
\affiliation{Department of Astronomy,  University of California,  Berkeley,  CA 94720-3411,  USA}

\author{Thomas G. Brink}
\affiliation{Department of Astronomy,  University of California,  Berkeley,  CA 94720-3411,  USA}

\author{Liangjun Chen}
\affiliation{Guangxi Key Laboratory for Relativistic Astrophysics,  School of Physical Science and Technology,  Guangxi University,  Nanning 530004, People's Republic of China}

\author{Dawei Xu}
\affiliation{National Astronomical Observatories, Chinese Academy of Sciences,  Beijing
100101,  People's Republic of China}

\author{Jing Wang}
\affiliation{National Astronomical Observatories, Chinese Academy of Sciences,  Beijing
100101,  People's Republic of China}

\begin{abstract}
The origin of the compact broad-line region (BLR) of active galactic nuclei (AGNs) is still an open question. To address the issue, 
we investigate the long-term variability of the radio-quiet quasar PG~1416$-$129 
using archival multiwavelength data together with our new spectroscopic and photometric monitoring observations from 2020 to 2025.
Our spectral analysis enables us to reinforce the existence of an inner optically thin BLR with full width at half-maximum intensity
$\mathrm{(FWHM) \approx 10^4\ \mathrm{km\ s^{-1}}}$, along with an outer optically thick classical BLR ($\mathrm{FWHM\approx 10^3\ \mathrm{km\ s^{-1}}}$) that is sensitive to the continuum from the ultraviolet to the X-rays over the past $\sim$ 30 yr. 
PG~1416$-$129 is found to be distinct from the identified changing-look AGNs in 
the $\Gamma-{\rm log}(L_{\mathrm{X}}/L_{\mathrm{Edd}})$ diagram, owing to its quite 
hard X-ray spectra in the high state.  
Explaining the hard X-ray spectra by additional disk reflection proposed by previous studies implies that 
the classical BLR in this system is generated in a zone partially photonionized by the hard X-ray photons emitted from the reflection.
\end{abstract}

\keywords{galaxies: active –- quasars: emission lines –- quasars: individual (PG~1416$-$129)}


\section{Introduction} \label{sec:intro}

Active galactic nuclei (AGNs) constitute a class of extremely luminous astrophysical objects powered by gas accretion onto a central supermassive black hole (SMBH) via an accretion disk. 
The gas surrounding the central SMBH is photoionized by the  radiation from the disk, which produces strong broad and narrow emission lines (\citealt{2015ARA&A..53..365N}).   
The geometry and kinematics of the broad-line region (BLR), owing to its proximity to the central SMBH, play a pivotal role in estimating the mass of the central SMBH under the virial assumption (\citealt{2014SSRv..183..253P}).

Complexities in the broad-line profiles (e.g., H$\beta$, H$\alpha$) have been revealed since the 1990s through various methods, including large-sample analysis, reverberation mapping, and photoionization-model calculations 
(\citealt{2000The,2007ApJ...654..754N,2008ApJ...683L.115H,2009A&A...495...83M,2010MNRAS.403.1759Z,2012ApJ...760..126H,2011ApJ...741..104Z,2015ApJ...812...99L,2018ApJ...856...78A,2020ApJ...905...75H,2025ApJ...987...14W}). 
In some cases, their broad emission lines can be described by a superposition of two kinematically independent components. 
The two components are commonly referred to as the classical broad component (hereafter BC; full width at half-maximum intensity $\mathrm{(FWHM)}\approx 10^3\ \mathrm{km\ s^{-1}}$, or alternatively intermediate component by \citealt{2008ApJ...683L.115H,2020ApJ...905...75H}, intermediate Gaussian component by \citealt{2009ApJ...700.1173Z})  and the very broad component (hereafter VBC; $\mathrm{FWHM}\approx 10^4\ \mathrm{km\ s^{-1}}$; e.g., \citealt{2000The,J2011STRONG}).

Various scenarios have been proposed to account for the complexity of the BLR. Some proposed that the VBC likely originates from optically thin gas clouds situated closer to the central engine than those responsible for the BC (e.g., \citealt{1995ApJ...441..507S,2000The,2010MNRAS.403.1759Z,2016RAA....16..146L,2025ApJ...987...14W}).
The comprehensive photoionization model calculated by \citet{2004ApJ...606..749K} further indicates that the VBC can arise from the innermost portion of the BLR, where the Balmer-line emissivity is intrinsically low, rather than from a spatially distinct emission-line region. Based on high-cadence reverberation mapping, \citet{2020ApJ...905...75H} argued that the VBC in PG~0026+129 likely originates from the accretion disk.

The luminous radio-quiet (RQ) quasar PG~1416$-$129 ($\alpha = \mathrm{14^{hr}19^m03^s.8}$, $\delta = -13\degr 10\arcmin 44\arcsec$; J2000), at a redshift of $z = 0.129280$, is particularly suitable for studying 
the properties of the BLR owing to the dramatic disappearance of the traditional H$\beta$ broad 
component in a spectrum taken in 2000 (\citealt{1992ApJS...80..109B,2000The}).  
By covering both H$\beta$ and H$\alpha$, follow-up spectroscopy taken by \citet{J2011STRONG} in 2010 allows the authors to argue against the optically thin model given its flat Balmer decrement in the high-velocity wing.  

Here we investigate the BLR properties of PG~1416$-$129 using multiwavelength monitoring data, including photometry and spectra obtained from 2020 to 2025. The analysis reveals a much weaker response of the VBC to the continuum than that of the BC, supporting the optically thin model for the VBC in this object.  

The paper is organized as follows. 
We report our new imaging and spectroscopy of the object in Section~\ref{sec:datared}, along with the data reduction. Section~\ref{sec:analysisresults} presents the analysis and results. 
In Section~\ref{sec:discuss}, we discuss the nature of the very broad component, the hard X-ray spectra of PG~1416$-$129, and the implications of the $\Gamma-{\rm log}(L_{\rm X}/L_{\rm Edd})$ relation for the origin of the classical BLR. Our findings are summarized in Section~\ref{sec:conclu}.
The $\rm \Lambda$ cold dark matter ($\Lambda$CDM) cosmological model with parameters $\rm H_{0} = 70\ \mathrm{km\ s^{-1}\ Mpc^{-1}}$,  $\Omega_{\rm M}= 0.3$,  and $\Omega_{\Lambda}= 0.7$ (\citealt{2007ApJS..170..377S}) is adopted throughout.


\section{Observations and Data Reduction} \label{sec:datared}

\subsection{Photometry}

The object was monitored in the standard Johnson-Bessel $V$ band using the GWAC-F60A/B telescopes
(\citealt{2026arXiv260424260X}) during four observing campaigns from 2020 to 2023. Both telescopes, operated jointly by the National Astronomical Observatories of the Chinese Academy of Sciences (NAOC) and Guangxi University, are identical in design. Each is equipped with an Andor $2048 \times 2048$ pixel CCD mounted at the Cassegrain focus, providing a field of view of $19\arcmin \times 19\arcmin$. Exposure times ranged from 150 to 400 s, depending on prevailing weather conditions. The observational log is summarized in Table~\ref{tab:photobs}.

Raw images were reduced using standard procedures within the IRAF\footnote{IRAF is distributed by the National Optical Astronomy Observatory, which is operated by the Association of Universities for Research in Astronomy, Inc., under a cooperative agreement with the U.S. National Science Foundation.} (\citealt{1986SPIE..627..733T,1993ASPC...52..173T}) software package, including bias subtraction and flat-fielding. Dark-current correction was omitted, as its effect on the photometric measurements was negligible owing to the CCD being cooled to $-60^\circ$~C.

Following standard aperture photometry, absolute photometric calibration was carried out using several nearby comparison stars, whose $V$-band magnitudes were drawn from the fourth United States Naval Observatory (USNO) CCD Astrograph Catalog (UCAC4; \citealt{2013AJ....145...44Z}). The resulting calibrated magnitudes and their corresponding 1$\sigma$ uncertainties are reported in Table~\ref{tab:photobs}.

\begin{table}[htbp]
\centering\scriptsize
\caption{\label{tab:photobs} Observation Log and Photometry}
\begin{tabular}{lcccc}
\hline\hline 
Obs. Date    & Telescope & Filter    & Exp.   & Brightness     \\ 
            &    	    &            & (s)        & (mag)   	      \\ 
(1)         &(2)        &(3)        &(4)        	   &(5)      	 \\ 
\hline
2020 Feb. 2	& F60A	&$V$	        &400	   			& $17.45\pm0.04$\\
2021 Mar. 7 & F60B	&$V$			&150				& $17.41\pm0.06$   \\
2022 May 25	& F60A	&$V$			&180				& $16.81\pm0.04$    \\
2023 July 19& F60A	&$V$			&250				& $17.03\pm0.06$  \\ \hline
\end{tabular}
\end{table}

\subsection{Spectroscopy}
\subsubsection{Observations}

Long-slit spectroscopy was conducted using the Beijing Faint Object Spectrograph and Camera (BFOSC) mounted on the 2.16~m telescope (\citealt{2016PASP..128k5005F}) at the Xinglong Observatory of NAOC, as well as the Kast double spectrograph (\citealt{miller1993}) on the Shane 3~m telescope at Lick Observatory. Five spectra were obtained between 2020 and 2025. The observational log is summarized in Table \ref{tab:specobs}, with UTC dates provided.

On 2020 February 27, the Lick spectrum was obtained using grism 600/4310 on the blue side and grating 300/7500 on the red side, yielding broad wavelength coverage from 3600 to 10,700~\AA\ at spectral resolutions of $\sim 5$~\AA\ and $\sim 12$~\AA\ on the blue and red sides, respectively. The resolution on the blue side is comparable to those achieved in the studies by \cite{1992ApJS...80..109B}, \cite{2000The}, and \cite{J2011STRONG}. The 2\arcsec-wide slit was aligned at or near the parallactic angle (\citealt{1982PASP...94..715F}) to minimize differential light losses caused by atmospheric dispersion.

Owing to the faintness of the target (see below), a lower spectral resolution was adopted for the 
other four spectra taken from 2021 to 2025 by the Xinglong 2.16~m telescope.
Specifically, grism G4 and a slit width ranging from 1.8\arcsec\ to 2.3\arcsec\ were used, resulting in a resolution of $\sim 10$ \AA\ and wavelength coverage of 3850--8000 \AA. The resolution was determined from night-sky emission lines and calibration-lamp spectra. Two consecutive exposures were made in each observational run to enhance the signal-to-noise ratio (S/N).

All five spectra were acquired as close to the meridian as possible to minimize atmospheric dispersion. The exposure time for each frame ranged from 1800 to 3600 s, adjusted according to prevailing weather conditions and spectral resolution. During each observing run, wavelength calibration was performed using iron-argon comparison lamps, while flux calibration was carried out with spectra of standard stars from the Kitt Peak National Observatory (\citealt{1988ApJ...328..315M,1972Standards}).

\begin{table}[htbp]
\centering\scriptsize
\caption{\label{tab:specobs}Log of Spectroscopic Observations}
\begin{tabular}{lcccc}
\hline\hline 
Obs. Date      & Telescope      & Resolution   & Exp.  & slit    \\ 
           &                & (\AA)              & (s)       &(\arcsec) \\ 
(1)           &(2)             &(3)           &(4)             &(5)  \\ 
\hline
2020 Feb. 27   & Lick/Kast  & 5, 12        & 3660$\times$1, 1200$\times$3  &2 \\
2021 Apr. 6  & Xinglong & 10          & 3600$\times$2                 & 1.8  \\
2022 Feb. 22   & Xinglong & 10        & 3600$\times$2                 & 2.3 \\
2022 May 25   & Xinglong & 10         & 1800$\times$2                 & 1.8 \\
2025 Mar. 5   & Xinglong & 10         & 3600$\times$2                 & 1.8 \\
\hline
\end{tabular}
\end{table}

\subsubsection{Data Reduction}
\label{sec:datareduction}

The two-dimensional (2D) spectra were reduced with standard IRAF procedures, including bias subtraction, flat-field correction, and cosmic-ray removal.
The one-dimensional (1D) spectrum of each frame was extracted with the \texttt{apall} task, with proper source and sky-background apertures.
Each extracted spectrum was then calibrated in wavelength and in flux using the corresponding comparison arc, standard star, and airmass.
Telluric absorption features around 6860~\AA\ and 7600~\AA\ were subsequently removed from each spectrum by using the corresponding standard-star spectrum.

The two 1D spectra obtained during consecutive exposures in 
the same night were then combined by the weights proportional to exposure time.
The Galactic extinction was then removed for the four combined spectra with the color excess $E(B-V)$ taken from the NASA/IPAC Extragalactic Database (NED), assuming the $R_V = 3.1$ extinction law (\citealt{1989The}). All of the 
combined spectra were then transformed to the rest frame, with the flux density multiplied by a factor of $1+z$.

\begin{figure*}[ht]
\centering
\includegraphics[scale=0.55]{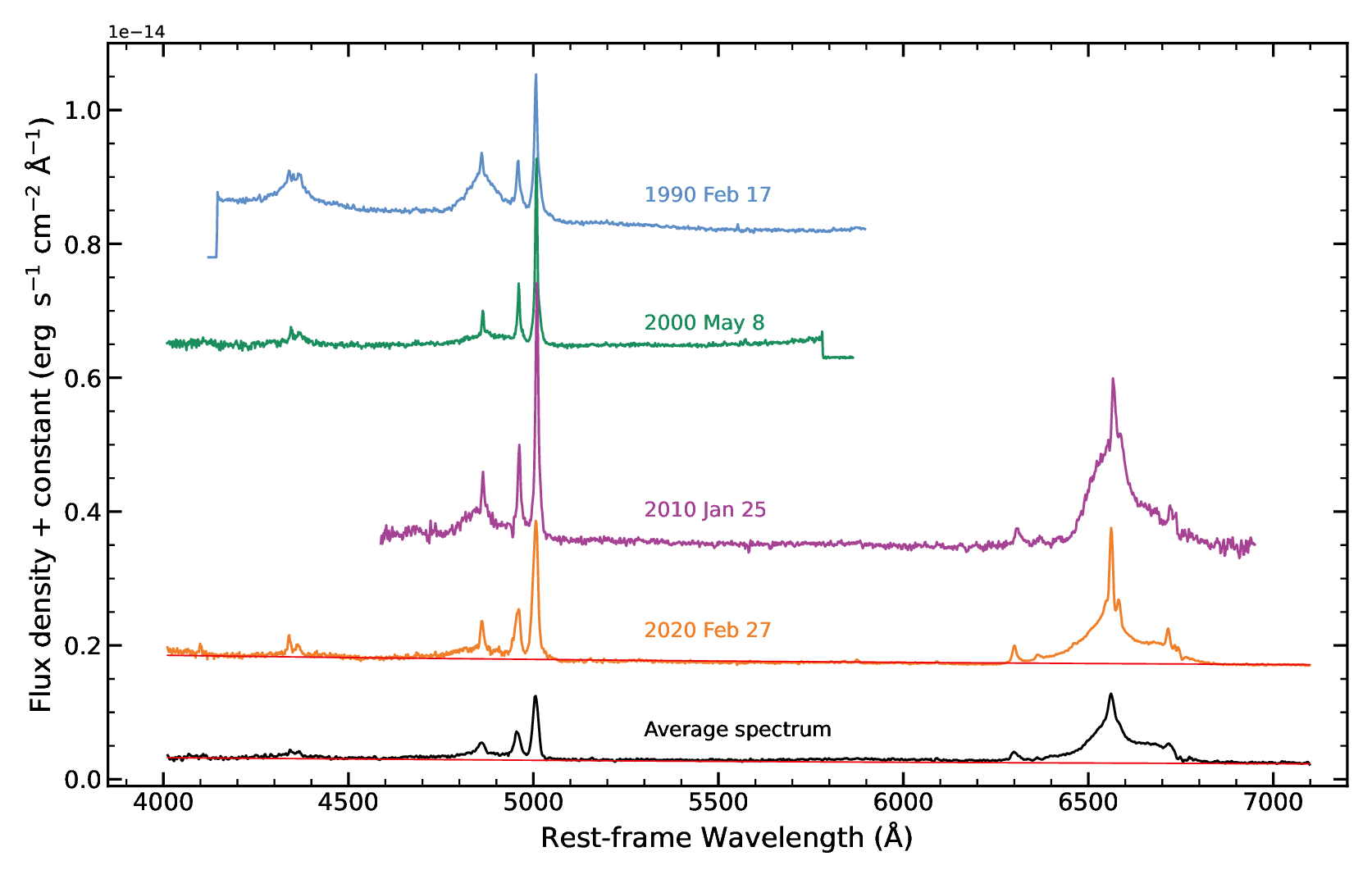}
\caption{Comparison of the rest-frame spectra of PG~1416$-$129 taken at multiple epochs. 
The 1990 Feb. 17 spectrum is from \cite{1992ApJS...80..109B}, the 2000 May 8 spectrum is from \cite{2000The}, and the 2010 Jan. 25 spectrum is from \cite{J2011STRONG}. 
For clarity, each spectrum has been vertically offset by an arbitrary amount. The average spectrum shown in the 
bottom curve is derived from the mean of the four spectra obtained by the Xinglong 2.16 m telescope 
between 2021 April 6 and 2025 March 5. In both the average spectrum and Shane spectrum, 
the continuum is modeled by a power-law function that is overplotted by the red curves.}
\label{fig:profile_compare} 
\end{figure*}

\begin{figure*}[htbp]
\centering
\includegraphics[scale=0.7]{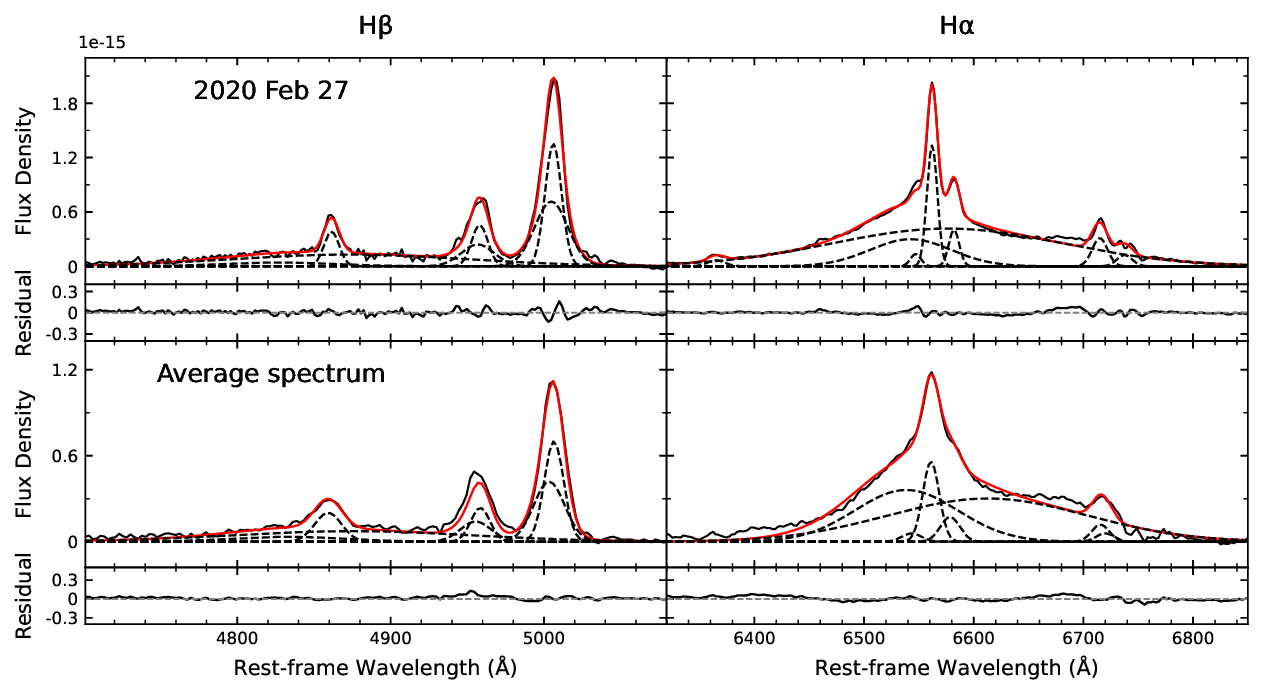}
\caption{Demonstration of the modeling of the line profiles in the $\rm H{\beta}$ (left panels) 
and $\rm H{\alpha}$ (right panels) spectral regions for the Shane and Xinglong average spectra. 
In each panel, the continuum-subtracted spectrum is displayed in black. The red curve 
represents the final best-fit model in which each individual Gaussian component is depicted by a dashed line. The subpanel located below each emission-line spectrum displays the residuals.
}
\label{fig:emfitting}  
\end{figure*}

\section{Analysis and Results} \label{sec:analysisresults}

\subsection{Optical Spectroscopy}

The temporal spectral evolution of the object is presented in Figure~\ref{fig:profile_compare}, which includes three archival spectra from the literature: the 1990 spectrum from \cite{1992ApJS...80..109B}, the 2000 spectrum from \cite{2000The}, and the 2010 spectrum from \cite{J2011STRONG}.
The four Xinglong spectra taken from 2021 to 2025 are combined to enhance the S/N for subsequent analysis. 
The new Lick/Shane and Xinglong average spectra are analyzed as follows.

\subsubsection{AGN Continuum} \label{subsec:contremoval}

Owing to the extremely weak \ion{Fe}{2} complex, the continuum can be adequately modeled by a simple power-law function in both spectra. 
The modeling is performed through  minimization over the rest-frame wavelength range 
4500--7200~\AA,  except for the regions with known strong emission lines ($\rm{H\alpha,~H\beta,~H\gamma,~H\delta}$,  [\ion{S}{2}] $\lambda\lambda$6716,  6731, 
[\ion{N}{2}] $\lambda\lambda$6548, 6583,  [\ion{O}{1}] $\lambda$6300,  
[\ion{O}{3}] $\lambda\lambda$4959, 5007).  The best-fit continuum is overplotted in Figure~\ref{fig:profile_compare} with the red curves.

\subsubsection{Line-Profile Fitting} \label{subsec:linefitting}

For both the Shane spectrum and the average spectrum, after removing the underlying continuum, the line profiles in both the $\rm H{\alpha}$ and $\rm H{\beta}$ regions are
modeled by a series of Gaussian functions by using
the SPECFIT task (\citealt{1994Fitting}) within the IRAF software package.
Specifically, seven Gaussian components are utilized to reproduce the line profiles in the $\rm H{\beta}$ region. The [\ion{O}{3}] $\lambda\lambda$4959, 5007 doublet is modeled with a narrow core component and a broad blueshifted component (e.g., \citealt{2005AJ....130..381B}; \citealt{J2011STRONG}; \citealt{2018ApJ...858...49W}; \citealt{2013ApJ...762...51Z}; \citealt{2014MNRAS.441.3306H}; \citealt{2017ApJ...839..120W}). The $\rm H{\beta}$ emission line is fitted by a combination of three Gaussian functions: a narrow component, a classical broad component ($\rm H\beta_{B}$), and a very broad component ($\rm H\beta_{VB}$). 
Seven or eight Gaussian components are necessary to properly describe the emission in the $\rm H{\alpha}$  region. Similarly to H$\beta$, three components are required to fit the H$\alpha$ line profile. 
A weak narrow Gaussian function is included in the fitting to account for the 
[\ion{Fe}{10}] $\lambda6374$ line in the spectrum obtained on 2020 February 27. The flux ratios of the [\ion{O}{3}] $\lambda\lambda$4959, 5007 and [\ion{N}{2}] $\lambda\lambda$6548, 6583 doublets are fixed to their theoretical values of 1:3.

The results of the above spectral  fitting are shown in Figure~\ref{fig:emfitting} and  
listed in Table~\ref{tab:emeasure_par}. 
All fluxes are reported by scaling the spectra to the total 
[\ion{O}{3}] $\lambda$5007 flux of the 1990 spectrum, 
$F([\mathrm{O\,III}]~\lambda5007) = (3.10 \pm 0.23) \times 10^{-14}\ 
\mathrm{erg\ cm^{-2}\ s^{-1}}$.
The centroid velocity shift of each fitted Gaussian component (i.e., the BC and VBC) is calculated using the relativistic formula 
$\Delta v=c[(\lambda'/\lambda)^2 - 1]/[(\lambda'/\lambda)^2 + 1]$, 
where $c$ is the speed of light, $\lambda'$ represents the modeled centroid wavelength of either the broad or the very broad component, and $\lambda$ denotes the fitted wavelength of the corresponding narrow component. A positive value denotes a redshift, while a negative value indicates a blueshift.  All reported uncertainties represent 1$\sigma$ confidence levels and reflect only those arising from the spectral modeling. 


\begin{table*}
\centering
\caption{Emission-line Measurements for PG~1416$-$129} \label{tab:emeasure_par}	
\begin{tabular}{cccc} 
\hline\hline 
Line ID & Flux       & FWHM          & $\Delta v$       \\ 
& ($\mathrm{10^{-15}~erg ~s^{-1}~cm^{-2}}$) & \multicolumn{2}{c}{($\mathrm{km~s^{-1}}$)}  \\ 
(1) & (2) & (3) & (4) \\
\hline
\multicolumn{4}{c}{1990  Feb. 17$^a$}  \\ 
\cline{2-3}
$\rm H\beta_B$        & $27.8\pm1.4$                     & $4480\pm190$             & $-185\pm50$            \\   
$ \rm H\beta_{VB} $    & $53.6\pm2.6$                     & $11,000\pm1000$          & $1300\pm540$           \\   
\multicolumn{4}{c}{2000 May 8$^a$}   \\  
\cline{2-3}
$ \rm H\beta_B$        & $1.9\pm0.8$                      & $1440\pm440$         & $308\pm203$     \\   
$ \rm H\beta_{VB} $    & $23.2\pm0.9$                     & $8550\pm430$         & $1240\pm230$       \\  
\multicolumn{4}{c}{2010 Jan. 25$^a$}                                                  \\  
\cline{2-3}
$ \rm H\beta_B$       & $18.9\pm1.2$                     & $4980\pm250$             & $-1360\pm180$          \\  
$ \rm H\beta_{VB}$     & $19.2\pm1.0$                     & $10,300\pm400$            & $2390\pm190$           \\  
$ \rm H\alpha_B$      & $63.8\pm4.6$                     & $4370\pm170$             & $-1160\pm100$          \\   
$ \rm H\alpha_{VB}$   & $94.2\pm4.1$                     & $9300\pm190$             & $2100\pm160$           \\  
\multicolumn{4}{c}{2020 Feb. 27$^b$}                   \\  
\cline{2-3}
$ \rm H\beta_B$        & $ 3.5\pm 1.5 $                      &$5280 \pm 300$   &  $-2130 \pm 390$  \\  
$ \rm H\beta_{VB}$    & $ 23.1\pm 5.8$                    &$11,080 \pm 310$  & $720 \pm 180$  \\   
$ \rm H\alpha_B$      & $ 25.7\pm 7.2$                    &$ 3990\pm 380$   & $-900 \pm 150$  \\   
$ \rm H\alpha_{VB}$   & $ 102.3\pm 25.9$                   &$11,340 \pm 180$     & $640 \pm 110$    \\   
\multicolumn{4}{c}{Average spectrum in 2021--2025$^b$}                                                \\ 
\cline{2-3}
$ \rm H\beta_B$        & $ 5.1\pm1.6 $             & $ 5430\pm480  $    & $-1640\pm860  $   \\   
$ \rm H\beta_{VB}$    & $ 23.3\pm2.9 $             & $ 11,360\pm400$    &$ 960\pm130 $   \\   
$ \rm H\alpha_B$      & $ 68.2\pm8.3 $             & $ 5060\pm620  $    & $ -1030\pm250$   \\   
$ \rm H\alpha_{VB}$   & $ 110.8\pm13.6 $           & $ 9740\pm490  $    & $ 2360\pm90 $   \\
\hline
\end{tabular}
\tablecomments{$^a$Results quoted from \citet{J2011STRONG}. $^b$This study.}
\end{table*}


\subsection{X-ray Emission} 
\label{subsec:xray}

The X-ray emission of PG~1416$-$129, retrieved from the ROSAT, Ginga, ASCA, RXTE, XMM-Newton, Swift, and eROSITA survey catalogs via the HEASARC database\footnote{http://heasarc.gsfc.nasa.gov}, is summarized and compared in Table \ref{tab:comparing_Xemi}. 
Given the reported values of flux and photon index $\Gamma$, 
Column (4) lists the calculated logarithmic X-ray fluxes in the common energy range 0.3--2.4 keV assuming a 
power-law photon spectrum. A typical value of $\Gamma=1.8$ (\citealt{2009ApJ...690.1322W}) is adopted in the calculation for cases without a reported catalog value.

Multiple snapshots of the object have been obtained by the Swift X-ray Telescope (XRT; \citealt{2005SSRv..120..165B}) spanning from 2013 to 2023.
The photon-counting mode data were reprocessed using the {\it xrtpipeline} task of the
{\sc heasoft} package (version 6.31.1).
To enhance the S/N, we initially stacked exposures in Dec. 2013, Sep. 2015, and Dec. 2018. Counts were extracted from a circular region with a radius of 50\arcsec\ centered on the source position. The background estimate was derived from a concentric annulus with inner and outer radii set at 60\arcsec\ and 100\arcsec, respectively. Photons with grades ranging from 0 to 12 were selected using the {\it xselect} task for constructing both source and background spectra. Ancillary response files were generated utilizing the {\it xrtmkarf} task along with exposure maps; energy redistribution files resulted as outputs from this process. 

\begin{figure*}[ht]
\centering
\includegraphics[scale=0.5]{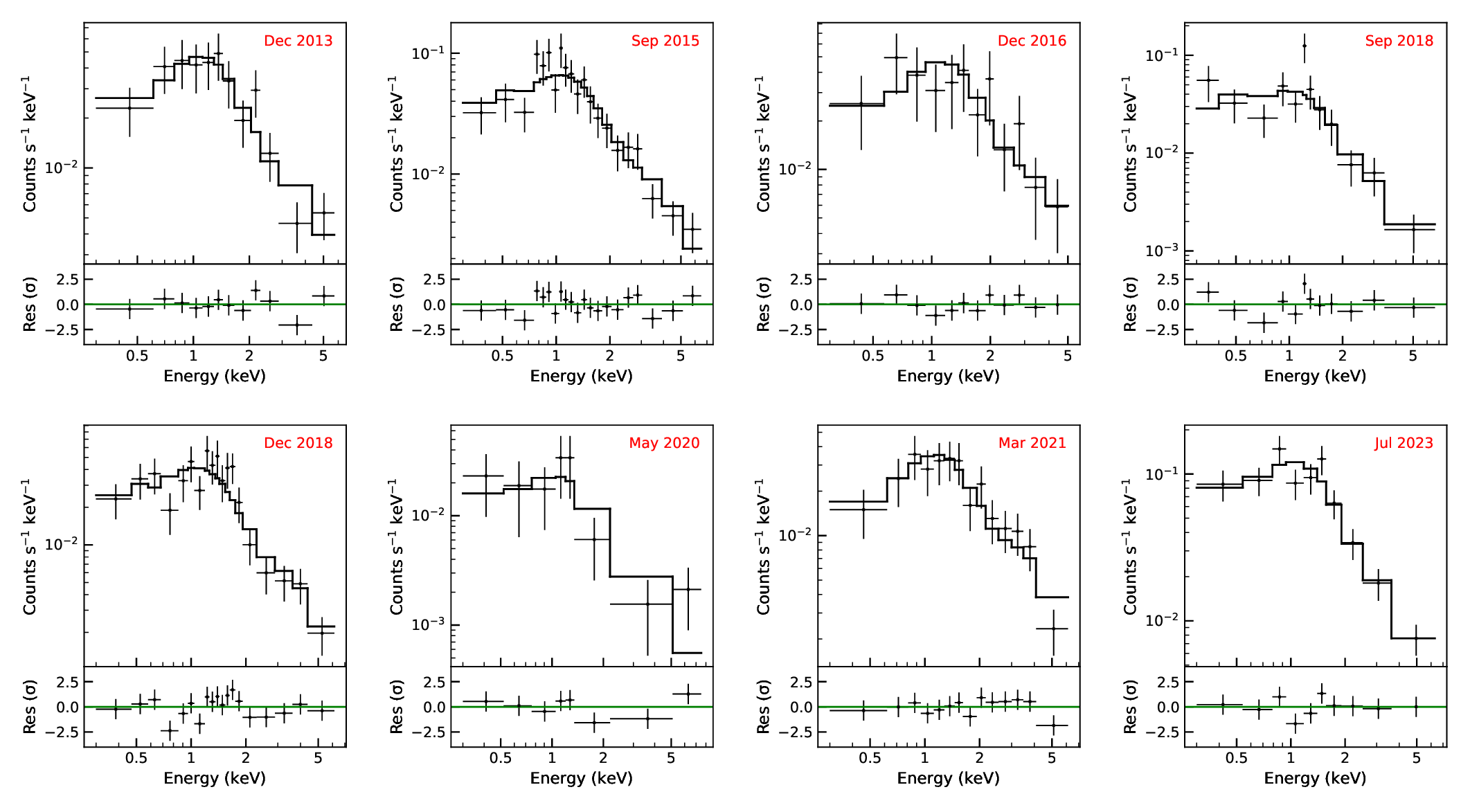} 
\caption{Swift/XRT X-ray spectra of PG~1416$-$129 at different epochs. Single power-law fits and their residuals are shown.
The data points are displayed with modest grouping, which was applied prior to spectral fitting for numerical stability (see Section~\ref{subsec:xray} for details).
The spectra of Dec. 2013, Sep. 2015, and Dec. 2018 were stacked by observations close in time. See also Table \ref{tab:swiftpar}.
}
\label{fig:SWXRT_spec}  
\end{figure*}

Because of the low photon counts, we then fitted each of the spectra over an energy range of 0.3--10 keV by employing a simple 
model of \it{tbabs*powerlaw} \rm (\citealt{2000ApJ...542..914W}). In all cases, the Galactic neutral hydrogen absorption is 
adopted to be $N^{\rm Gal}_{\rm H}=7.1\times10^{20}\,\text{cm}^{-2}$ (\citealt{2016A&A...594A.116H}).
The optimal fit parameters are determined by minimizing $C$-statistics (\citealt{2017A&A...605A..51K}). 
Given the low photon statistics, the XRT spectra were modestly grouped prior to fitting to ensure numerical stability. We verified that this grouping does not affect our broad-band continuum measurements (photon index and flux).
The task of {\it cflux} was then utilized to compute flux values corrected for 
Galactic absorption within the range of 0.3--2.4 keV. 
The fittings of the X-ray spectra are displayed in Figure~\ref{fig:SWXRT_spec}.  
The best-fit $\Gamma$ and estimated 
X-ray flux are listed in Table~\ref{tab:swiftpar}, in which all the reported uncertainties correspond a 
90\% significance level.  

\begin{table*}[]
\centering\small
\begin{threeparttable}
\caption{\label{tab:comparing_Xemi}Comparison of X-Ray Emission}
\begin{tabular*}{\textwidth}{@{\extracolsep{\fill}}lcccc}
\hline\hline
Mission & Obs. Date & \(\Gamma\) & \(\log F_\mathrm{0.3-2.4\,keV}/\mathrm{(erg\ s^{-1}\ cm^{-2})}\) & Ref.\\ 
(1) & (2) & (3) & (4) & (5) \\ \hline
ROSAT & 1991 Jan. 21 & 1.4 & $-11.39$ & 1 \\
Ginga & 1991 Jan. 21 & 1.8 & $-11.34$ & 2 \\
ROSAT & 1992 Jan. 22 & 1.8 & $-11.43$ & 4 \\
ASCA & 1994 July 29 & 1.8 & $-11.29$ & 5 \\
ASCA & 1994 July 29 & 1.8 & $-11.11$ & 6 \\
RXTE & 1998 Aug. 21 & 1.2 & $-12.21$ & 3 \\
XMM-Newton & 2004 July 14 & 1.8 & $-11.63\pm0.01$ & 7 \\
XMM-Newton & 2008 July 29 & 1.7 & $-11.31 \pm 0.07$ & 8 \\
Swift & 2013--2016 & 1.8 & $-11.44 \pm 0.02$ & 9 \\
eROSITA & 2020 Jan. 23 & 2.0 & $-11.67 \pm 0.04$ & 10 \\
\hline
\end{tabular*}
\begin{tablenotes}
\item{All fluxes have been converted to the 0.3--2.4 keV band using the corresponding reported photon index \(\Gamma\). 
For cases without a reported \(\Gamma\), a typical value of \(\Gamma = 1.8\) is adopted.}
\item{References: (1) \citealt{2016A&A...588A.103B}; (2) \citealt{1997MNRAS.288..920L}; (3) \citealt{2007A&A...466...23P}; (4) \citealt{white1995}; (5) \citealt{2005ApJS..161..185U}; (6) \citealt{2000MNRAS.316..234R}; (7) \citealt{2020A&A...641A.136W}; (8) \citealt{2008A&A...480..611S}; (9) \citealt{2020ApJS..247...54E}; (10) \citealt{2024A&A...682A..34M}.}
\end{tablenotes}
\end{threeparttable}
\end{table*}

\begin{table*}[htbp]
\centering\small
\begin{threeparttable}
\caption{\label{tab:swiftpar}PG~1416$-$129 X-Ray Spectra and Fit Parameters of  Swift/XRT Observations}
\begin{tabular}{ccccc}
\hline\hline 
ObsID       & Obs. Date       & Exp.   & $\Gamma$         & $\log F_\mathrm{0.3-2.4keV}/\mathrm{(erg\ s^{-1}\ cm^{-2})}$  \\ 
            &                      & (s)      &                           &  \\				
(1)         & (2)                  & (3)      & (4)                       & \multicolumn{1}{c}{(5)}                     \\ \hline				
00049481001 & 2013 Dec. 19 & 706      & \multirow{2}*{ 1.5$^{+0.1}_{-0.1}$} & \multirow{2}*{$-11.64^{+0.05}_{-0.05} $}      \\				
00049481002 & 2013 Dec. 22 & 641      &~ & ~      \\				
00049481004 & 2015 Sep. 7  & 1261     & \multirow{2}*{ $1.7^{+0.1}_{-0.1}$} & \multirow{2}*{$-11.49^{+0.04}_{-0.04}$}      \\				
00049481005 & 2015 Sep. 9  & 514      & ~ & ~      \\				
00049481006 & 2016 Dec. 16  & 671      & 1.5$^{+0.2}_{-0.2}$ & $-11.67^{+0.07}_{-0.07}$\\	
00049481007 & 2018 Sep. 8  & 1184     & 2.0$^{+0.2}_{-0.2}$ & $-11.64^{+0.06}_{-0.06}$\\
00049481008 & 2018 Dec. 24  & 1144     & \multirow{2}*{$1.8^{+0.1}_{-0.1}$} &\multirow{2}*{$-11.71^{+0.04}_{-0.04}$}      \\				
00049481009 & 2018 Dec. 26  & 1526     & ~ & ~      \\				
00049481010 & 2020 May 29  & 566      & 1.8$^{+0.5}_{-0.3}$ &$-11.83^{+0.11}_{-0.11}$\\		
00089050001 & 2021 Mar. 08  & 1940     & 1.3$^{+0.1}_{-0.1}$ & $-11.79^{+0.05}_{-0.05}$\\
00049481012 & 2023 July 18 & 932     & 1.8$^{+0.1}_{-0.1}$ & $-11.23^{+0.04}_{-0.04}$ \\ \hline				
\end{tabular} \small
\end{threeparttable}
\end{table*}

\subsection{Ultraviolet Emission}  
\label{subsec:uvemission}

The Swift/UVOT data (\citealt{2005SSRv..120...95R}), acquired simultaneously with the XRT exposures described above, provide decade-long monitoring 
at ultraviolet (UV) wavelengths, spanning from December 2013 to July 2023. Twelve epochs are available, with exposure durations ranging from 56 to 1061~s.
The observation log of the UVOT is listed in Table~\ref{tab:uvot}.

Photometry was performed using the standard UVOT task \texttt{uvotsource} (HEASoft v6.36). Source counts were extracted within a circular aperture with a radius of 5\arcsec.
This radius matches the 10 unbinned pixel aperture for which UVOT photometric zero points are defined, making aperture corrections unnecessary. The background is estimated in a concentric annulus with  inner and outer radii of 10\arcsec\ and 20\arcsec, respectively. The photometric zero points, coincidence-loss corrections, and large-scale sensitivity maps were drawn from the latest \texttt{CALDB} calibration database (\citealt{2008MNRAS.383..627P,2010MNRAS.406.1687B}). The coincidence-loss-corrected count rates were converted to AB magnitudes (\citealt{1983ApJ...266..713O}) using the standard UVOT calibration.

For a subset of the exposures, the pipeline returned an undefined magnitude (a value of 99) owing to a failure in the small-scale sensitivity correction from the \texttt{CALDB}, 
although the source was significantly detected with high S/N and a reliable flux density. For these cases, we derived the AB magnitude from the measured flux density ($F_\nu$ in units of mJy) using the relation 
$\mathrm{mag_{AB}}= -2.5\log F_{\nu}+16.4$ (for $F_\nu$ in mJy). 
The brightness converted from flux by us was validated by a comparison with the pipeline-derived brightness, when both measurements were available. The comparison returned a consistency better than 0.015~mag (mean absolute difference = 0.006 mag).
The final UVOT AB magnitudes and their associated 1$\sigma$ uncertainties are listed in Table~\ref{tab:uvot} and plotted in the second panel of Figure~\ref{fig:lightcurve+xrayflux}.

\begin{table*}[htbp]
\centering\small
\setlength{\tabcolsep}{4pt}
\begin{threeparttable}
\caption{\label{tab:uvot} Swift/UVOT photometry of PG~1416$-$129 }
\begin{tabular*}{\textwidth}{@{\extracolsep{\fill}}lcccccccc}
\hline\hline
ObsID & Obs. Date & UVM2 Exp. & UVM2 & UVW1 Exp. & UVW1 & UVW2 Exp. & UVW2 \\
      &            & (s)  & Mag  & (s)  & Mag  & (s)  & Mag \\
\hline
00049481001 & 2013 Dec. 19 & 241.90 & 19.08(11) & 209.49 & 18.63(9) & 241.89 & 18.95(8) \\
00049481002 & 2013 Dec. 22 & 211.38 & 19.43(14)$^a$ & 206.74 & 18.66(9)$^a$ & 211.39 & 19.00(9)$^a$ \\
00049481003 & 2014 Mar. 26 & 55.88 & 18.92(20)$^a$ & 97.73 & 18.44(10) & 55.87 & 18.68(14) \\
00049481004 & 2015 Sep. 07 & 126.75 & 19.17(16)$^a$ & 124.06 & 18.65(12)$^a$ & 126.73 & 18.83(11)$^a$ \\
00049481005 & 2015 Sep. 09 & 85.42 & 19.05(18) & 84.59 & 18.48(13) & 85.41 & 18.41(11) \\
00049481006 & 2016 Dec. 16 & 90.28 & 18.81(16) & 76.79 & 18.63(16) & 90.32 & 18.61(12)$^a$ \\
00049481007 & 2018 Sep. 08 & 386.57 & 19.01(9) & 402.43 & 18.45(6) & 386.57 & 18.65(6) \\
00049481008 & 2018 Dec. 24 & 161.19 & 19.21(15) & 148.97 & 18.81(12) & 161.19 & 18.64(9) \\
00049481009 & 2018 Dec. 26 & 309.82 & 19.09(10) & 297.07 & 18.66(8) & 309.80 & 18.79(7) \\
00049481010 & 2020 May. 29 & -- & -- & -- & -- & 377.98 & 18.87(7) \\
00089050001 & 2021 Mar. 08 & -- & -- & -- & -- & 1061.31 & 18.52(4) \\
00049481012 & 2023 Jul. 18 & 317.68 & 18.25(7) & 270.25 & 17.87(6) & 317.69 & 17.95(5) \\
\hline
\end{tabular*}
\begin{tablenotes}
\item{NOTE: All magnitudes are reported in the AB photometric system. Uncertainties are expressed in units of 0.01 mag (e.g., 19.08(11) denotes $19.08 \pm 0.11$ mag). The superscript ``$^a$'' identifies epochs for which the standard UVOT pipeline failed to deliver a reliable magnitude owing to inaccuracies in the small-scale sensitivity (SSS) correction; for these cases, AB magnitudes were derived instead from the measured flux density (see Section~\ref{subsec:uvemission}). For the observation on 2014 March 26 (ObsID 00049481003), the simultaneous XRT exposure yielded insufficient photon counts for inclusion in our X-ray spectral analysis; however, the corresponding UVOT data were fully processed and are included in this work. A dash (``--'') indicates that the given filter was not employed during that epoch.}
\end{tablenotes}
\end{threeparttable}
\end{table*}

\subsection{Long-term Multiwavelength Light Curves} 
\label{subsec:longtermlc}

\begin{figure*}[ht]
\centering
\includegraphics[scale=0.6]{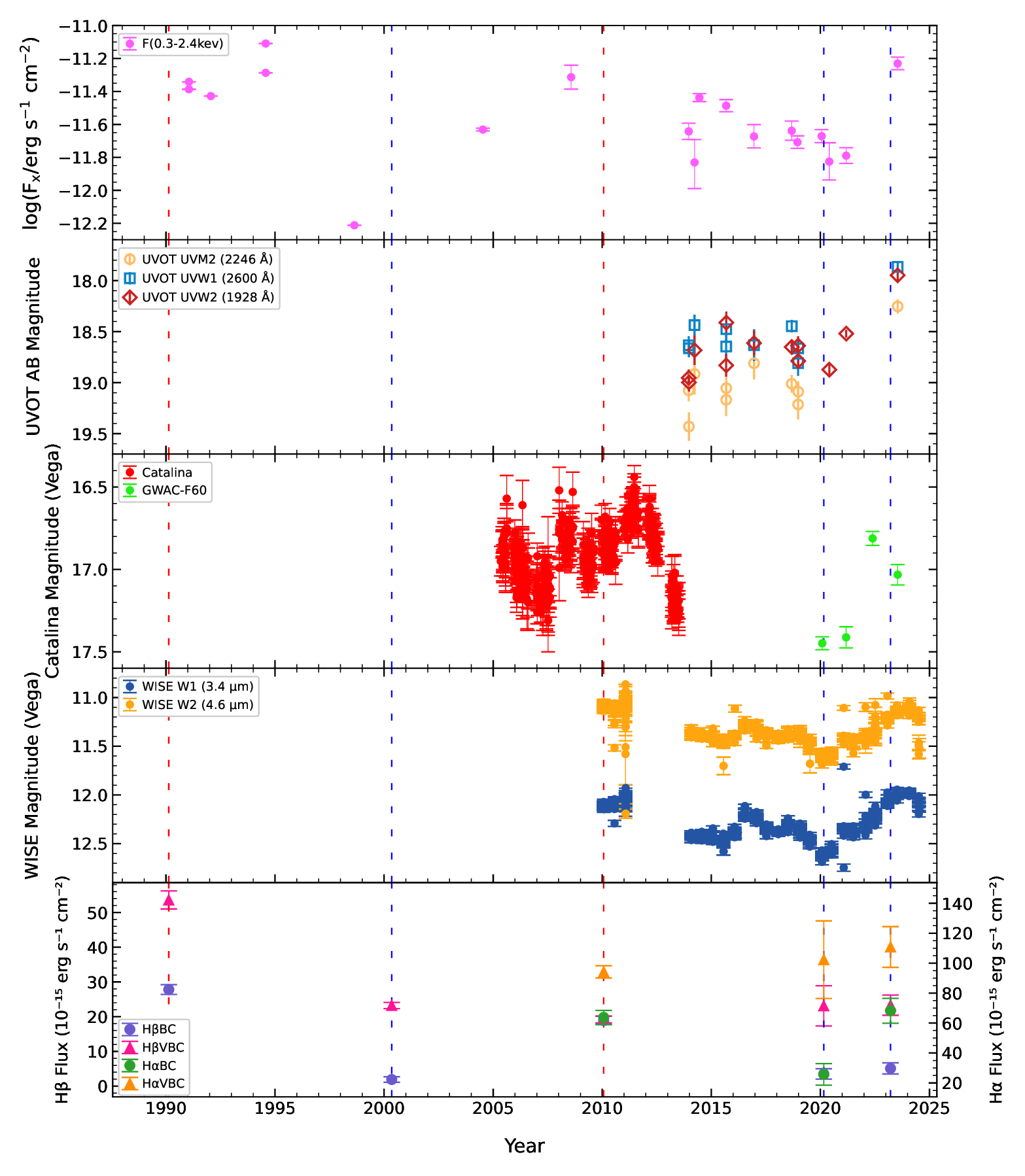} 
\caption{Long-term multiwavelength light curves of PG~1416$-$129 in the 0.3--2.4 keV energy range, UV, optical, MIR, and emission lines (from top to bottom).  
The vertical dashed lines mark the epochs of spectroscopy; the red and blue ones denote a spectrum in the ``bright'' and ``dim'' states,  respectively. In the ``bright''
state,  the object exhibits a spectrum in which both classical broad and very broad $\rm H\beta$ emission lines are prominent. A spectrum with a weak classical broad component and the persistent very broad component is identified in the ``dim'' state.}
\label{fig:lightcurve+xrayflux}  
\end{figure*}

With the observations and analysis described above, Figure~\ref{fig:lightcurve+xrayflux} presents the long-term multiwavelength light curves of the object, incorporating the optical and mid-infrared (MIR) data extracted from various archival databases.  These data are from the Catalina Real-time Transient Survey (CRTS;  \citealt{2009ApJ...696..870D}) and the Wide-field Infrared Survey Explorer (WISE; \citealt{2010AJ....140.1868W, 2011ApJ...731...53M}) in both the $w1=3.4~\mu\mathrm{m}$ and $w2=4.6~\mu\mathrm{m}$ bands.

The light curves presented in Figure~\ref{fig:lightcurve+xrayflux} enable a direct comparison of continuum variability at multiple wavelengths. The continuum in X-rays, UV ($uvw2$), and MIR exhibits a coherent and gradual decline from 2013 to 2020.
This trend was followed by a pronounced brightening at all wavelengths from X-rays to MIR in 2023. 
In addition, the amplitude of the brightening is found to systematically increase toward shorter wavelengths (e.g., \citealt{2015ApJ...806..129E,2016ApJ...821...56F}),  
consistent with the well-known scenario of reprocessing in an accretion flow (\citealt{2007MNRAS.380..669C}), where emission at progressively shorter wavelengths originates from smaller, hotter radii.

A comparison of the continuum light curves at multiple wavelengths with the Balmer emission-line fluxes measured at the five epochs 
reveals a clear difference between the classical BC and the VBC.
Generally speaking, although the variation of the BC fluxes of both H$\alpha$ and H$\beta$ roughly follows the long-term continuum variations, the flux of VBC remains unchanged within the uncertainties during the past two decades.
In particular, the Swift/UVOT $uvw2$ band ($1928$~\AA) emission, taken as a proxy of the Lyman limit ($912$~\AA), indicates that the VBC is insensitive to variations of the ionizing continuum, which implies that the VBC and BC are produced 
in regions with different environments.

\section{DISCUSSION} \label{sec:discuss}


\subsection{The Optically Thin Very Broad Component}
\label{subsec:vbc_discuss}

By decomposing the Balmer line profiles into a classical BC and a VBC, 
our multiepoch spectroscopic analysis over 25 yr and complementary long-term archival monitoring across X-ray, UV, optical, and MIR bands reveal that the VBC remains stable in both H$\alpha$ and H$\beta$ for PG~1416$-$129. In contrast, the variation of the classical BC of both lines roughly followed the behavior of the multiwavelength
continuum.  This stability of the VBC motivates us to argue that the VBC in PG~1416$-$129 comes from an optically thin emission-line region close to the central SMBH.

This result confirms and substantially strengthens the findings of \citet{2000The}, who reported that the Balmer recombination line intensity of the VBC is independent of the incident ionizing continuum in a medium with ionization parameter $U\approx 10^{-2}$ at $r\approx 10^{17.5}$~cm.\footnote{The current result is based on a substantially longer monitoring timescale than our previous study (\citealt{J2011STRONG}), which likely explains why the earlier result deviated from the present findings.}
In this case,  
the line intensity simply scales as $I\propto n_{\mathrm{e}}^2 V$ (\citealt{1990ApJ...363L..21F}), where 
$n_{\mathrm{e}}$ and $V$ are the electron density and gas volume, respectively.

There is now ample evidence supporting that multiple kinematically distinct components are 
required to reproduce 
the observed broad emission-line profiles in a fraction of AGNs. For instance, in addition to 
a narrow Fe\,{\sc ii}-correlated intermediate-width (FWHM $\approx  1000$--4000\,km~s$^{-1}$) component, 
a broad inner-BLR component (i.e., the VBC in this study) has been identified in large quasar 
samples through a two-component broad-line decomposition (e.g., \citealt{2008ApJ...683L.115H}; \citealt{2009ApJ...700.1173Z}). \citet{2009ApJ...700.1173Z} further suggested, based on the double-peaked cross-correlation function of Mrk~79, that the two components differ in their reverberation mapping timescales.
An additional redshifted VBC 
($\mathrm{FWHM\approx1\times10^4\ km\ s^{-1}}$) with a bulk velocity of 
$\Delta\upsilon\approx1\times10^3\ \mathrm{km\ s^{-1}}$) is required to properly reproduce the 
H$\beta$ line profile in radio-loud quasar Ton~580 (=~B2~1128+315) (\citealt{2014A&A...564A..89S}).
A requirement of a VBC with $\mathrm{FWHM\approx7570\ km\ s^{-1}}$ is reported in the line-profile 
modeling of quasar PG~0026$+$129 by \citet{2020ApJ...905...75H}.

The physical origin of the broad inner-BLR component is, however, still an open issue. 
By focusing on the strong H$\alpha$ line emission, our line-profile modeling suggests that the BC and VBC come from different emission-line regions. 
In addition to the different responses to the level of incident ionizing photons,
the BC and VBC show distinct kinematics. 
In contrast to an almost constant outflow velocity $\sim1000\ \mathrm{km\ s^{-1}}$ for the BC, the VBC shows an inflow 
with variable velocities of $\sim600$--2000 $\mathrm{km\ s^{-1}}$.
Some authors argue that the inner-BLR component might have an accretion-disk 
origin, similar to the case in AGNs with double-peaked broad-line profiles (e.g., \citealt{2003AJ....126.1720S, 2004A&A...423..909P, 2009MNRAS.400..924B, 2017ApJ...835..236S, 2025ApJ...987...14W}). 
Based on the near-zero reverberation lag between the VBC and continuum and an asymmetric double-peaked root-mean-square profile, \citet{2020ApJ...905...75H} conclude that the VBC of PG 0026+129 originates from the innermost accretion disk; Such a disk-origin component is expected to respond to the continuum since reverberation of the VBC ($F_{\rm var} \approx 4\%, \mathrm{CCF}~r_{\rm max} \approx 0.7$) is in fact detected.
On the other hand, a BLR structure with two distinct components, differing in both origin and location, has been proposed by \citet{2024MNRAS.529..393N}  based on reverberation mapping of SDSS J125809.31+351943.0. 
In this model, the low-velocity BLR component exhibits a single-peaked profile and responds to accretion disk activity, while the high-velocity component (FWHM $\approx 7000$ km s$^{-1}$) shows a double-peaked profile and is independent of disk variations. This component is interpreted as a rotating ring-like structure possibly originating from tidally disrupted dusty clumps, with its insensitivity to state transitions attributed to two factors: it is ionized primarily by coronal hard X-rays, which vary little across transitions, and its clumpy origin is decoupled from the instantaneous thermal state of the disk.


\subsection{The Hard X-ray Spectra of PG~1416$-$129}
\label{subsec:hardxray}

\begin{figure}
\centering
\includegraphics[width=\columnwidth]{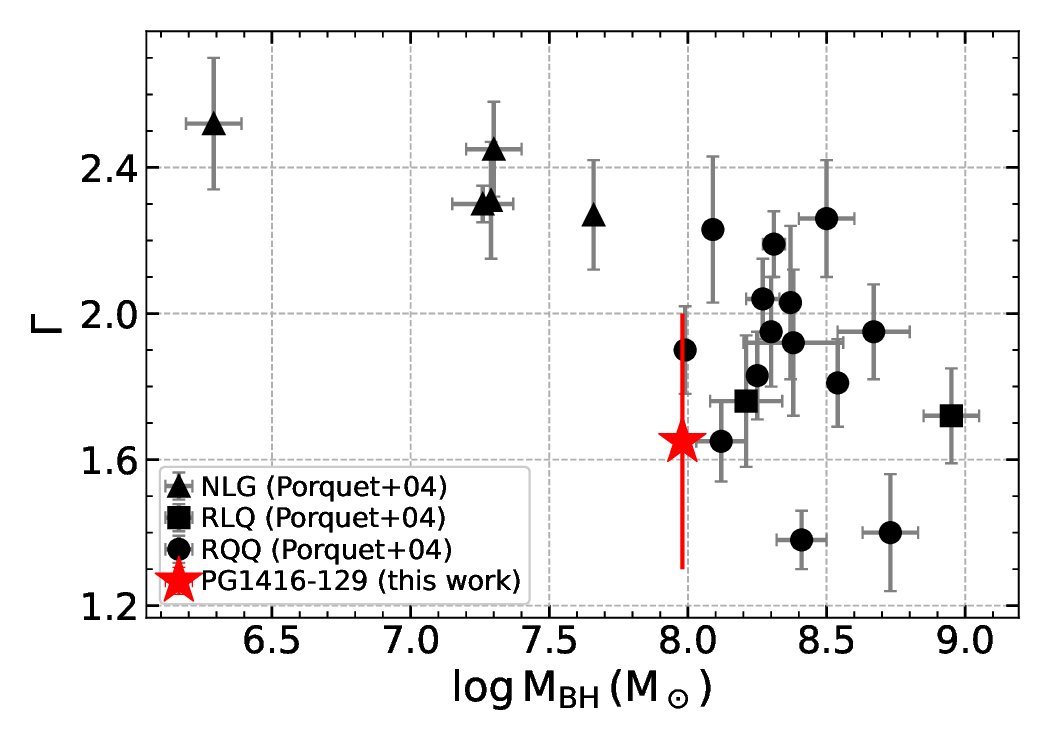}
\caption{Hard X-ray photon index ($\Gamma_{2\text{--}5\,\mathrm{keV}}$) versus logarithmic black hole mass for PG~1416$-$129 along with the 21 low-redshift PG quasars studied by  \citet{2004A&A...422...85P}.
Black circles,  triangles, and squares represent radio-quiet quasars (RQQ), narrow-line galaxies (NLG), and radio-loud quasars (RLQ), respectively; PG~1416$-$129 (red star) is overplotted at $\log(M_\mathrm{BH}/M_\odot)=7.98\pm0.02$, the weighted-mean of the three virial mass estimates obtained from different calibrations (\citealt{J2011STRONG}). 
The vertical red bar corresponds to the range of the photon indices obtained from Swift/XRT spectra over the 0.3--10~keV band during 2018--2025 ($\Gamma=1.3$--2.0, with a mean
of $\langle\Gamma\rangle=1.65$).
}
\label{fig:gamma_mbh}
\end{figure}

The photon indices $\Gamma$ obtained from the the multi-epoch Swift/XRT observations
in this study
range from 1.3 to 2.0 (see Table~\ref{tab:swiftpar}). Such a wide range is actually comparable 
to the previously reported $\Gamma$ listed in Table~\ref{tab:comparing_Xemi}. 
With the wide range of $\Gamma$ and a SMBH mass of $\log M_{\rm BH}/M_\odot = 7.98 \pm 0.02 $
estimated by \citet{J2011STRONG},
PG~1416$-$129 is shown in the $\Gamma_{2\text{--}5\,\mathrm{keV}}$ versus $\log M_{\mathrm{BH}}$ diagram of \citet{2004A&A...422...85P} in Figure~\ref{fig:gamma_mbh}.
Compared with other RQ quasars, PG~1416$-$129 is not an outlier, although it actually lies at the hard photon index end. 
The average $\Gamma$ for PG~1416$-$129 is calculated to be 1.67, somewhat lower than the average value of $\langle\Gamma_{2-5~\rm{keV}}\rangle=1.90\pm0.27$ determined from the XMM-Newton spectra of RQ quasars (see Table 11 of \citealt{2004A&A...422...85P}).

Both extrinsic and intrinsic scenarios have been proposed to understand the quite hard photon indices 
observed in a fraction of AGNs, although they cannot be distinguished in the current study
because of the limited quality of our dataset. 
In the extrinsic scenario, a strong warm absorber with \ion{O}{7} and \ion{O}{8} 
absorption features is required to reproduce the observed hard X-ray spectrum with $\Gamma\approx 1.4$. 
Correcting the absorption results in intrinsic photon indices of $\Gamma_\mathrm{int}\approx1.87$--1.92 (0.3--10 keV; \citealt{2004MNRAS.355...73A}) and $\approx1.85$ for PG~1114+445 (0.3--12 keV; \citealt{2005A&A...432...15P}), comparable to the typical values for RQ quasars. 

An observed hard spectrum could be alternatively explained by an additional disk-reflection component 
in the intrinsic scenario, which produces a high-energy Compton reflection hump due to 
the inverse-Compton upscattering of the inner disk’s extreme UV or UV seed photons by the 
energetic electrons in a compact corona (\citealt{2005MNRAS.358..211R}). 
\citet{2007A&A...466...23P} argued that the 2004 time-integrated XMM-Newton spectrum of 
PG~1416$-$129 with a measured $\Gamma = 1.56 \pm 0.04$ could be well reproduced by the X-ray-ionized reflection on the accretion-disk surface, which results in an intrinsically steep spectrum with $\Gamma = 1.78 \pm 0.04$. 
However, two other models, a warm absorber/emitter plus a power law and a smeared absorption from a 
relativistic outflow ($v\approx0.18c$), cannot be excluded.

\begin{figure}
\centering
\includegraphics[width=\columnwidth]{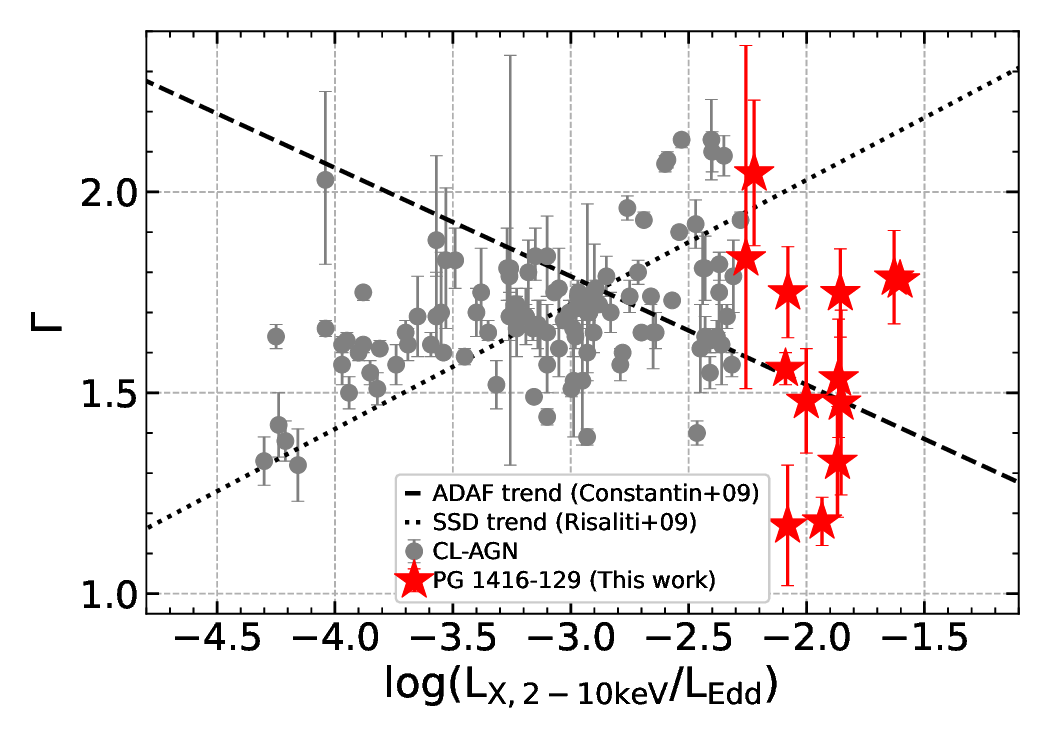}
\caption{Photon index $\Gamma$ versus Eddington-scaled X-ray luminosity log(${L_{{\rm X,2-10\,keV}}/L_{\rm Edd}}$) for PG~1416$-$129 and a combined sample of CL-AGNs. The gray filled circles represent CL-AGNs compiled from the literature (\citealt{2025MNRAS.537.1099L,2022ApJ...930...46L,2020ApJ...890L..29A,2015ApJ...800..144L}). 
The measurements of PG~1416$-$129 at multiple epochs are denoted by the red stars. The dashed and dotted lines show the empirical trends for the advection-dominated accretion flow (ADAF; \citealt{2009ApJ...705.1336C}) and the standard disk corona (SSD; \citealt{2009ApJ...700L...6R}), respectively. 
}
\label{fig:vshape}
\end{figure}

\subsection{$\Gamma-{\rm log}(L_{\rm X}/L_{\rm Edd})$ Relation and the Origin of the Classical BLR} 
\label{subsec:vshape_discuss}

Figure~\ref{fig:vshape} shows the $\Gamma-{\rm log}(L_{\rm X}/L_{\rm Edd}$) diagram for not only PG~1416$-$129 
(red stars), but also the changing-look AGNs (CL-AGNs; gray circles) compiled from the literature. 
One can see that PG~1416$-$129 behaves quite differently from the CL-AGNs in the diagram. Initially, PG~1416$-$129 shows much higher $L_{\rm X}/L_{\rm Edd}$
than the CL-AGNs. Also, although the object follows the prediction of the 
standard Shakura-Sunyaev disk (SSD; \citealt{1973A&A....24..337S}) at its low state, 
much harder X-ray spectra, inconsistent with the prediction of the advection-dominated accretion flow (ADAF) models (\citealt{2009ApJ...705.1336C}), are revealed in its high state.

The distinct behaviors described above motivate us to argue that 
PG~1416$-$129 differs from CL-AGNs in the origin of the variations. There is now accumulating evidence supporting that 
CL phenomenon is driven by a variation of the accretion rate, although the 
exact underlying physics is still an open question (e.g., \citealt{2018ApJ...862..109Y,2019ApJ...874....8M,2025ApJS..278...28G}; see also \citealt{2024SerAJ.209....1K} for a comprehensive review). 
A transition in accretion modes between SSD and ADAF has been revealed in a fraction of CL-AGNs (e.g., \citealt{2020ApJ...890L..29A,2022ApJ...930...46L}). 
On the contrary, detailed previous X-ray spectral analysis has shown that the hard X-ray spectrum observed in PG~1416$-$129 can likely result from an additional disk-reflection component (e.g., \citealt{2007A&A...466...23P}; see also \citealt{2005MNRAS.358..211R} for the reflection model). 
Such a scenario further implies that the classical broad-line emission
observed in PG~1416$-$129 is related to the hard X-ray emission from the reflection corona, taking into account the positive dependence of the classical broad-line emission on the X-ray (and also optical and MIR)  continuum revealed in this study.
Actually, it has long been known that a partially ionized zone emitting a significant number of Balmer-line photons 
can be generated in AGNs via photoionization (with a cross section $\sigma\propto\nu^{-3}$) by the plentiful hard X-ray photons produced in the accretion-disk corona (e.g., \citealt{1992ApJ...387...95F, 2006agna.book.....O}).


\section{Conclusions} \label{sec:conclu}

Spectroscopic and photometric monitoring were performed for the luminous radio-quiet 
quasar PG~1416$-$129 in 2020--2025 to study its long-term variability. 
Combining our spectral analysis and multiwavelength long-term light 
curves obtained from archival data allows us to arrive at the following two results. 
\begin{enumerate}
\item In addition to the classical BLR ($\mathrm{FWHM \approx 10^3\ km\ s^{-1}}$) exhibiting coherent variability across the UV, optical, X-ray, and MIR continuum bands, our analysis strengthens the evidence for an inner, optically thin BLR component with $\mathrm{FWHM \approx 10^4\ km\ s^{-1}}$, as it shows no measurable response even to the strong UV variability observed during the monitoring period. 

\item In contrast to identified CL-AGNs, PG~1416$-$129 shows quite hard X-ray spectra in its high state in 
the $\Gamma-{\rm log}(L_{\mathrm{X}}/L_{\mathrm{Edd}})$ diagram. By ascribing the hard X-ray spectra to an additional disk reflection as proposed by previous X-ray spectral analysis, the variability in X-ray and optical spectra implies that the classical BLR is generated in a partially ionized zone photonionized by the hard X-ray photons emitted from the reflection. 
\end{enumerate}


\begin{acknowledgments}

We thank the anonymous referee for a careful review and helpful suggestions that greatly improved the manuscript. 
Dr. Stefanie Komossa provided helpful comments and discussion. 
This study is supported by the National Natural Science Foundation of China under grants 12273054 and 12173009,  the Strategic Pioneer Program on Space Science, Chinese Academy of Sciences, grants XDA15052600 and XDA15016500. 
J.W. is paritally supported by the National Key R\&D Program of China (2024YFA1611700, 2024YFA1611701). 
The study is supported  by the Open Project Program of the Key Laboratory of Optical Astronomy, NAOC, CAS. 
S.Y. acknowledges the National Key R\&D Program of China (2025YFA1614101). 
A.V.F.'s research group at U.C. Berkeley received financial assistance from the Christopher R. Redlich Fund, as well as donations from Gary and Cynthia Bengier, Clark and Sharon Winslow, 
Alan Eustace and Kathy Kwan, Timothy and Melissa Draper, Briggs and Kathleen Wood, Ellyn and Alan Seelenfreund (W.Z. is a Bengier-Winslow-Eustace Specialist in Astronomy, T.G.B. is a Draper-Wood-Seelenfrend Specialist in Astronomy), and numerous other donors.  

Special thanks go to the staff at Xinglong Observatory as a part of NAOC for their instrumental and observational help; likewise, we are grateful to the staff at Lick Observatory.
A major upgrade of the Kast spectrograph on the Shane 3\,m telescope at Lick Observatory, led by Brad Holden, was made possible through gifts from the Heising-Simons Foundation, William and Marina Kast, and the University of California Observatories.
Research at Lick Observatory is partially supported by a generous gift from Google.
This study uses the NASA/IPAC Extragalactic Database (NED), which is operated by the Jet Propulsion Laboratory,  California Institute of Technology.
It also uses data collected by the Wide-field Infrared Survey Explorer (WISE),  which is a joint project of the University of California,  Los Angeles,  and the Jet Propulsion Laboratory/California Institute of Technology,  funded by the National Aeronautics and Space Administration (NASA).
\end{acknowledgments}

\vspace{5mm}
\facilities{Beijing 2.16 m, Lick Shane 3 m (Kast)}

\software{IRAF (\citealt{1986SPIE..627..733T}, \citealt{1993ASPC...52..173T}),
Heasoft, Xspec (\citealt{1996ASPC..101...17A}).
          }

\bibliography{PG_9}{}
\bibliographystyle{aasjournal}
\end{document}